\documentclass[10pt,a4paper]{article}
\usepackage{xurl}
\usepackage{singlecolumn}
\usepackage{amsthm,mathtools}
\usetikzlibrary{arrows.meta,positioning}

\numberwithin{equation}{section}

\theoremstyle{definition}
\newtheorem{theorem}{Theorem}[section]
\newtheorem{lemma}[theorem]{Lemma}
\newtheorem{proposition}[theorem]{Proposition}
\newtheorem{corollary}[theorem]{Corollary}
\newtheorem{example}[theorem]{Example}
\theoremstyle{remark}

\newcommand{\R}{\mathbb{R}}

\newcommand{\ii}{\mathrm{i}}
\newcommand{\Ree}{\operatorname{Re}}
\newcommand{\boxK}{\mathcal{K}}
\newcommand{\hull}{\mathcal{H}}
\newcommand{\conv}{\operatorname{conv}}
\newcommand{\sgn}{\operatorname{sgn}}

\title{\vspace{-1.2em}\bfseries Sharp Order Thresholds for Robust Strictly Positive\\Real Synthesis of Interval Polynomials\vspace{-0.4em}}
\author{\normalsize Tiancheng Xu\textsuperscript{1}\quad Guowei Dou\textsuperscript{1}\quad Xiang Ji\textsuperscript{1}\quad ZhengTai Xiong\textsuperscript{1}\quad Long Wang\textsuperscript{2,3}\quad Wensheng Yu\textsuperscript{1}}
\date{\vspace{-1.2em}}
\renewcommand{\runningtitle}{Sharp Order Thresholds for Robust SPR Synthesis}
\renewcommand{\reporttype}{}
\hypersetup{
  pdftitle={Sharp Order Thresholds for Robust Strictly Positive Real Synthesis of Interval Polynomials},
  pdfauthor={Tiancheng Xu, Guowei Dou, Xiang Ji, ZhengTai Xiong, Long Wang, and Wensheng Yu}
}

\begin{document}
\maketitle
\footnotetext[1]{School of Electronic Engineering, Beijing University of Posts and Telecommunications, Beijing 100876, China.}
\footnotetext[2]{Center for Systems and Control, College of Engineering, Peking University, Beijing 100871, China.}
\footnotetext[3]{Center for Multi-Agent Research, Institute for Artificial Intelligence, Peking University, Beijing 100871, China.}

\begin{abstract}
For interval families of real polynomials whose coefficients vary independently in closed intervals, we determine exactly the orders at which Hurwitz stability guarantees a common strictly positive real (SPR) numerator of the same degree. With a fixed leading coefficient, for every order $n\le9$, robust Hurwitz stability guarantees a single real numerator of degree $n$ such that every associated transfer function is strictly positive real at all real frequencies; for every $n\ge10$ there is a counterexample. When the leading coefficient also varies independently in a positive interval, the threshold drops to eight: a common numerator always exists for $n\le8$, and counterexamples exist for every $n\ge9$. Both thresholds are sharp, and the monic case extends the known interval-family synthesis result to order nine. The complete order classification has been formally verified in Lean~4.
\end{abstract}

\section{Introduction}\label{sec:intro}

Strictly positive real (SPR) transfer functions arise in passivity theory, absolute stability, adaptive control and system identification~\cite{DasguptaBhagwat1987,YuWang2008}. For one Hurwitz denominator $a$, taking $b=a$ gives $b/a=1$. For a real interval polynomial family, Kharitonov's theorem~\cite{Kharitonov1978} reduces stability testing to four vertices. The same vertices suffice to test a prescribed numerator~\cite{AndersonEtAl1990,WangYu2001}. Synthesis asks whether one can choose a single real polynomial $b$ of degree $n$ such that $\Ree[b(\ii\omega)/a(\ii\omega)]>0$ for every member $a$ of the stable family and every $\omega\in\R$.

Direct existence proofs are available for low-order interval families~\cite{AndersonEtAl1990,BetserZeheb1993,YuWangFourth2001,WangYu2001}. For a segment joining two polynomials, synthesis holds in every order~\cite{YuWangAckermann2004}. This paper settles the independent interval case completely, determining the exact order range in which Hurwitz stability guarantees equal-degree robust SPR synthesis and showing how the threshold changes when the leading coefficient is also allowed to vary.

A fixed positive leading coefficient can be scaled to one throughout the family. When $a_n$ varies, all lower coefficients share the same divisor $a_n$. Allowing the resulting ratios to vary independently can introduce unstable polynomials, as the cubic example in Appendix~\ref{sec:projective} shows. The table below summarizes the classification; a negative entry means that a Hurwitz-stable counterexample exists.
\begin{center}
\begin{tabular}{@{}lccc@{}}
\toprule
Order & $0\le n\le8$ & $n=9$ & $n\ge10$\\
\midrule
Fixed positive leading coefficient & Yes & Yes & No\\
Independent positive leading interval & Yes & No & No\\
\bottomrule
\end{tabular}
\end{center}

\begin{figure}[htbp]
\centering
\begin{tikzpicture}[
  node distance=7mm and 10mm,
  box/.style={draw, rounded corners=2pt, align=center, font=\small, inner sep=4.5pt, minimum height=9mm, fill=blue!3},
  neg/.style={draw, rounded corners=2pt, align=center, font=\small, inner sep=4.5pt, minimum height=9mm, fill=red!3},
  main/.style={draw, thick, rounded corners=2pt, align=center, font=\small\bfseries, inner sep=5pt, minimum height=9mm, fill=gray!8},
  arr/.style={-{Stealth[length=5pt]}, semithick}
]
  \node[box] (p9) {Theorem~\ref{thm:n9} (Sec.~\ref{sec:n9})\\Monic order nine $P_9$};
  \node[box, right=10mm of p9] (desc) {Descent chain (Sec.~\ref{sec:variable})\\$P_9\Rightarrow V_8\Rightarrow P_8\Rightarrow\cdots\Rightarrow V_4$\\and explicit $n\le3$ (Thm.~\ref{thm:V-le-8})};
  \node[neg, below=8mm of p9] (v9) {Theorem~\ref{thm:n9-counter} (Sec.~\ref{sec:negative}.1)\\Order-9 counterexample $\neg V_9$};
  \node[neg, right=10mm of v9] (asc) {Weak exclusion (Sec.~\ref{sec:negative}.2)\\$\mathcal{B}_9\Rightarrow\mathcal{B}_{10}\Rightarrow\cdots$\\yields $\neg P_n,\neg V_n$ for $n\ge10$};
  \node[main, right=10mm of desc, yshift=-10mm] (thm) {Theorem~\ref{thm:classification}\\Order classification\\$P_n\Leftrightarrow n\le9$\\$V_n\Leftrightarrow n\le8$};

  \draw[arr] (p9) -- (desc);
  \draw[arr] (v9) -- (asc);
  \draw[arr] (desc.east) -- (thm.west |- desc.east);
  \draw[arr] (asc.east) -- (thm.west |- asc.east);
\end{tikzpicture}
\caption{Logical roadmap of the main results. The upper branch establishes all positive cases; the lower branch establishes all counterexamples.}
\label{fig:roadmap}
\end{figure}
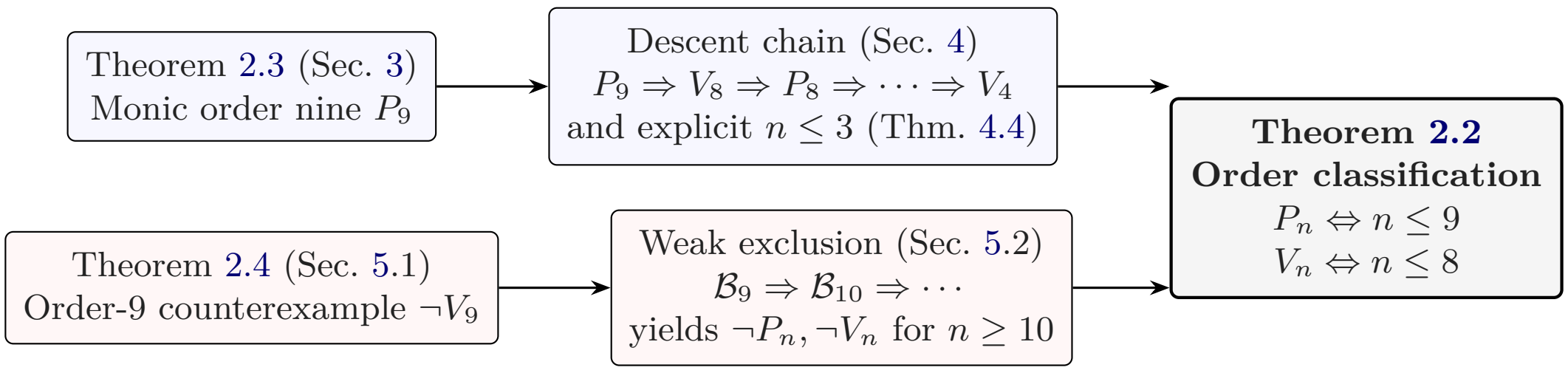

The two guarantees differ only at order nine. Figure~\ref{fig:roadmap} outlines the logical dependencies among the main results. Section~\ref{sec:problem} sets up the problem, convex duality and the alternating first-loss certificate. Section~\ref{sec:n9} proves the monic ninth-order existence theorem (Theorem~\ref{thm:n9}), and Section~\ref{sec:variable} propagates it down to all lower orders (Theorem~\ref{thm:V-le-8}). Section~\ref{sec:negative} constructs an explicit integer-endpoint variable-leading counterexample at order nine (Theorem~\ref{thm:n9-counter}) and propagates weak exclusion to all orders $n\ge10$, completing the proof of Theorem~\ref{thm:classification}. Three appendices collect an independent eighth-order proof outline (Appendix~\ref{sec:n8}), a two-direction lifting criterion for individual boxes (Appendix~\ref{sec:two-dir}), and a geometric analysis of the monic image and marginal intervals of variable-leading boxes (Appendix~\ref{sec:projective}).

\section{Problem Formulation and Main Classification Results}\label{sec:problem}

For an integer $n\ge0$, consider the interval family of real polynomials
\begin{equation}\label{eq:raw-box}
  \boxK = \left\{ a(s) = \sum_{j=0}^{n} a_j s^j : \ell_j \le a_j \le u_j \quad (0 \le j \le n) \right\},
\end{equation}
The endpoints are real with $\ell_j\le u_j$ and $0\notin[\ell_n,u_n]$. We call this a variable-leading box, and a monic box if $\ell_n=u_n=1$. Changing the signs of both numerator and denominator preserves their ratio, so assume $\ell_n>0$.

A polynomial is \emph{Hurwitz stable} if all its roots lie in the open left half-plane $\Ree s<0$. A box is Hurwitz stable if every member is. Factoring each member into real linear and quadratic factors with positive coefficients then gives $\ell_j>0$ for every $j$.

Following the equal-degree convention~\cite{YuWang2008}, a real polynomial $b \in \R[s]$ of exact degree $n$ (and nonzero when $n = 0$) is a \emph{common SPR numerator} for $\boxK$ if
\begin{equation}\label{eq:target}
  \Ree\frac{b(\ii\omega)}{a(\ii\omega)} > 0
  \qquad (\forall\,a \in \boxK,\ \forall\,\omega \in \R).
\end{equation}
Let $P_n$ assert that every monic Hurwitz box of order $n$ has such a numerator, and let $V_n$ denote the corresponding assertion when the leading coefficient may vary independently. The active indices form the set $S(\boxK)=\{j:\ell_j<u_j\}$ of size $k(\boxK)=|S(\boxK)|$.

With $t=\omega^2$, write the even and odd parts of $a$ on the imaginary axis as
\begin{equation}\label{eq:parity}
  a(\ii\omega) = E_a(t) + \ii\omega O_a(t), \qquad
  E_a(t) = \sum_{k \ge 0} a_{2k}(-t)^k, \qquad
  O_a(t) = \sum_{k \ge 0} a_{2k+1}(-t)^k,
\end{equation}
and similarly $b(\ii\omega) = E_b(t) + \ii\omega O_b(t)$. Define the real frequency pairing polynomial
\begin{equation}\label{eq:pairing}
  \Phi_a(b; t) \coloneqq E_a(t) E_b(t) + t\,O_a(t) O_b(t)
  = \Ree\bigl[b(\ii\omega)\overline{a(\ii\omega)}\bigr]
  = |a(\ii\omega)|^2 \Ree\frac{b(\ii\omega)}{a(\ii\omega)}.
\end{equation}
For fixed $t\ge0$, $(E_a,O_a)$ ranges over $[F_-,F_+]\times[H_-,H_+]$. The same four Kharitonov vertices realize the corners for every $t$~\cite{AndersonEtAl1990,WangYu2001,YuWang2008}. The widths are
\begin{equation}\label{eq:widths}
  W(t) \coloneqq F_+(t) - F_-(t) = \sum_{k \ge 0} (u_{2k} - \ell_{2k})\,t^k, \qquad
  V(t) \coloneqq H_+(t) - H_-(t) = \sum_{k \ge 0} (u_{2k+1} - \ell_{2k+1})\,t^k.
\end{equation}
Because $u_j - \ell_j \ge 0$, both $W$ and $V$ have nonnegative ordinary coefficients.

Let $r_a(t)$ be the coefficient row of $b\mapsto\Phi_a(b;t)/(1+t)^n$. In the coordinate $x=t/(1+t)$ it extends continuously to $x=1$, with endpoint rows $a_0e_0$ and $a_ne_n$ in the standard basis. Write $\hull(\boxK)$ for the compact convex hull of these rows for all $a\in\boxK$ and $0\le t\le\infty$.

\begin{lemma}[Origin separation and fixed-axis synthesis]\label{lem:hull-fixed}
Let $\boxK$ be a Hurwitz box of order $n \ge 1$ with $\ell_n > 0$.
\begin{enumerate}[label=(\roman*)]
  \item A common SPR numerator exists if and only if $0\notin\hull(\boxK)$. Every such numerator has $b_0,b_n>0$.
  \item A common SPR numerator exists if $W\equiv0$ or $V\equiv0$.
\end{enumerate}
\end{lemma}

\begin{proof}
(i) At zero, \eqref{eq:target} gives $b_0>0$. At infinity, $b_n/a_n\ge0$ and $\deg b=n$ imply $b_n>0$. Thus every row is positive on $b$, excluding zero from the convex hull. Conversely, if the hull omits zero, its point $p$ nearest zero satisfies $\langle r_a(t),p\rangle\ge\|p\|^2>0$ for every row. Its coordinates give the required numerator.

(ii) Let $c$ be the center. If $V\equiv0$, take $(E_b,O_b)=(\varepsilon E_c,O_c)$. The pairing is $tO_c^2+\varepsilon E_aE_c$. At zero and the positive roots of $O_c$, strict interlacing~\cite{Holtz2003} gives $E_aE_c>0$. At infinity exactly one normalized term is positive and the other vanishes. Compactness now gives a uniform choice of small $\varepsilon>0$. For $W\equiv0$ use $(E_c,\varepsilon O_c)$ instead.
\end{proof}

\begin{theorem}[Complete order classification for interval SPR synthesis]\label{thm:classification}
For every integer $n \ge 0$,
\begin{equation}\label{eq:classification}
  P_n \iff 0 \le n \le 9, \qquad V_n \iff 0 \le n \le 8.
\end{equation}
\end{theorem}

\begin{theorem}[Monic ninth-order synthesis]\label{thm:n9}
Every monic Hurwitz box of order nine has a common SPR numerator. Thus $P_9$ holds.
\end{theorem}

\begin{theorem}[Explicit ninth-order variable-leading counterexamples]\label{thm:n9-counter}
For each $\{0,1,4,5,8,9\}\subseteq S\subseteq\{0,\ldots,9\}$ there is a ninth-order Hurwitz box $\boxK_S$ with integer endpoints and active set $S$ for which no real polynomial $b$ of degree at most nine satisfies~\eqref{eq:target}. Even $b(s)+ls^{-1}+rs^{10}$ with $l+r\ge0$ cannot give a strictly positive pairing throughout the box at all positive frequencies.
\end{theorem}

\subsection{First loss and the choice of endpoint rows}\label{subsec:first-loss}

A \emph{weak numerator} is a nonzero real polynomial $b$ of degree at most $n$ with $\Phi_a(b;t)\ge0$ for the entire box and every $t\ge0$. Write $a^\#(s)=s^n a(1/s)$ and reverse $b$ with the same fixed length $n$. Then
\[
 \Phi_{a^\#}(b^\#;t)=t^n\Phi_a(b;1/t)\qquad(t>0).
\]
This exchanges the endpoints. The reversed leading coefficient may vary, so the marginal intervals after normalization cannot be treated as independent.

\begin{lemma}[Zeros of a weak numerator]\label{lem:weak}
Suppose $n\ge2$ and both axes have positive width. Every weak numerator has the form $b=s^e\widetilde b$ with $e\in\{0,1\}$, $\widetilde b$ Hurwitz with positive leading coefficient, and $\deg b=n-f$ for some $f\in\{0,1\}$. If each active interval is shrunk strictly into its interior, $b$ pairs strictly positively at every positive frequency on the smaller box. This box admits a strict solution of degree $n$.
\end{lemma}
\begin{proof}
For each $a$, the quotient $b/a$ is analytic on the closed right half-plane, including infinity, with nonnegative real part on the boundary. The minimum principle gives strict positivity in the interior, since an imaginary constant is incompatible with real coefficients and $b\ne0$. Evaluation on the positive real axis gives a positive leading coefficient. At a boundary zero the first nonzero Taylor term must have nonnegative real part on a right semicircle. It must therefore be linear with positive real derivative. At $\ii\omega\ne0$ this would put every $a(\ii\omega)$ on the same ray, since $b'(\ii\omega)/a(\ii\omega)>0$, contrary to the rectangle having interior. A zero at the origin is simple. Applying the argument to the reversed quotient gives $f\le1$.

For positive frequencies the smaller rectangle lies in the interior of the original one, where the nonzero pairing functional is strictly positive. Let $c$ be the center of the smaller box. The compactified pairing with $c$ is uniformly positive near both endpoints. On the remaining compact set the pairing with $b$ has a positive minimum. Thus $b+\delta c$ works for all sufficiently small $\delta>0$, including when both end coefficients of $b$ vanish.
\end{proof}

Starting at the center, increase all interval half-widths in the same proportion. The first family to lose strict feasibility is called critical. A pair $(a,t)$ is a contact of a weak numerator $b_*$ if $r_a(t)b_*=0$. We write $[t^j]P$ for the coefficient of $t^j$ in $P$.

\begin{proposition}[Alternation at first loss]\label{prop:loss}
Let $n\ge3$. If a Hurwitz family has no strict solution, its critical family $\boxK_*$ has the same active set and admits a weak numerator $b_*$, denominators $a^{(i)}\in\boxK_*$ and positive weights $\lambda_i$ such that
\begin{equation}\label{eq:rows}
  0\le t_0<\cdots<t_n\le\infty,\quad
  \lambda_i>0,\qquad \sum_{i=0}^n\lambda_i r_{a^{(i)}}(t_i)=0,\qquad
  r_{a^{(i)}}(t_i)b_*=0.
\end{equation}
Put $X=E_{b_*}$ and $C=O_{b_*}$ (the even and odd parts of $b_*$). Each interior contact selects a unique minimizing vertex $a^{(i)}$ and
\begin{equation}\label{eq:contact}
 (E_{a^{(i)}}(t_i),t_i O_{a^{(i)}}(t_i))=h_i(-C(t_i),X(t_i)),\qquad h_i\ne0.
\end{equation}
Call the multiplier $h_i$ the contact height. Its signs alternate, counting zero as negative and infinity as positive. For odd $n$ the contacts can be reselected for the same family and $b_*$ so that $t_0=0\iff e=1$ and $t_n=\infty\iff f=1$.
\end{proposition}

Equation~\eqref{eq:rows} certifies infeasibility. A strict solution would make every row positive and hence their weighted sum positive.
\begin{proof}
We divide the argument into three steps.

\emph{Step 1: Critical family, weak numerator and contact geometry.} At the center, the denominator itself serves as a strict numerator. By compactness, strict feasibility is an open condition in the common half-width scaling factor, so expanding from the center toward the original box first loses strict feasibility at a positive parameter; the resulting critical box $\boxK_*$ retains the original active set. Passing to a convergent subsequence of unit-norm strict numerators just before first loss yields a nonzero weak numerator $b_*$ for $\boxK_*$. Lemma~\ref{lem:hull-fixed} rules out a fixed axis and places $0\in\hull(\boxK_*)$. In any positive convex combination of compactified rows equal to zero, every summand has nonnegative inner product with $b_*$ and hence must annihilate $b_*$. Since the supporting hyperplane $\{r: r b_*=0\}$ has dimension at most $n$, Carath\'eodory's theorem represents $0$ with at most $n+1$ extreme rows.

At an interior contact $(a,t_i)$ ($0<t_i<\infty$), if $X(t_i)C(t_i)=0$, then the other component is nonzero by Lemma~\ref{lem:weak}. Holding the endpoint paired with the nonzero component fixed and varying the other axis between its two endpoints produces two nonnegative pairing polynomials vanishing at $t_i$, so their derivatives also vanish there; taking their difference forces at least a double root of the vanishing component, contradicting the strict root interlacing of $\widetilde b$. Hence $X(t_i),C(t_i)\ne0$. Minimizing independently on the two axes uniquely determines the vertex $a^{(i)}$, and $X(t_i)E_{a^{(i)}}(t_i)+t_i C(t_i)O_{a^{(i)}}(t_i)=0$ gives~\eqref{eq:contact}. Rows at a common frequency node can be merged.

\emph{Step 2: Dual polynomial and alternating signs.} For any test polynomial $g$ with $\deg g\le n$, put
\[
 D_g=XO_g-CE_g,\qquad
 \widehat D_g(x)=(1-x)^{n-1}D_g\bigl(x/(1-x)\bigr).
\]
The identity $D_g=0$ means that $g(\ii\omega)/b_*(\ii\omega)$ is an even rational function of $\omega$, i.e., $g(s)/b_*(s)=g(-s)/b_*(-s)$. Because all roots of $b_*$ except possibly a simple root at $0$ lie in the open left half-plane, any nonzero pole of the quotient would require a symmetric pole in the right half-plane, and a simple pole at $0$ would violate evenness. Thus $g/b_*$ is an even polynomial of degree at most one, hence constant. By dimension count, the linear map $g\mapsto \widehat D_g$ surjects onto all polynomials of degree at most $n-1$. By~\eqref{eq:contact}, an interior row $r_{a^{(i)}}(t_i)$ acts on $g$ as $h_i\widehat D_g(x_i)/(1+t_i)$, where $x_i=t_i/(1+t_i)\in(0,1)$. At the respective endpoints, when selected ($b_{*,0}=0$ or $b_{*,n}=0$),
\[
  D_g(0)=-b_{*,1}g_0,\qquad [t^{n-1}]D_g=b_{*,n-1}g_n
\]
with $b_{*,1},b_{*,n-1}>0$, giving negative and positive multipliers respectively. Since evaluations of degree-$(n-1)$ polynomials at up to $n$ distinct points are linearly independent, there are exactly $n+1$ nodes, and Lagrange interpolation yields the unique linear dependence (up to scale), whose $i$th coefficient is proportional to $\prod_{j\ne i}(x_i-x_j)^{-1}$. The signs of the multipliers therefore alternate strictly.

\emph{Step 3: Endpoint reselection for odd order.} A vanishing end coefficient ($e=1$ or $f=1$) guarantees that the corresponding endpoint row annihilates $b_*$ and is available, though it need not appear in the initial certificate. When $n$ is odd, the certificate has $n+1$ (an even number of) alternating rows. If $e=1$ and the origin is missing, prepend the available origin row (of negative sign): delete the old first row if its sign was negative, or the old last row if the old first row was positive; the remaining $n+1$ rows still alternate strictly. Similarly, if $f=1$ and infinity is missing, append the available infinity row (of positive sign): delete the old last row if positive, and otherwise delete the old first row. Because the total number of rows is even, the first and last rows have opposite signs, so appending infinity cannot delete a previously inserted origin row. Recomputing the positive weights $\lambda_i$ from the Lagrange interpolation relation on the new nodes completes the proof.
\end{proof}

For a universal monic theorem, a hypothetical failed box can first be widened slightly in every lower coordinate. Compactness preserves stability, and inclusion preserves failure. Proposition~\ref{prop:loss} then gives a critical box with every lower width positive.

\section{Proof of the monic ninth-order synthesis theorem}\label{sec:n9}

This section proves Theorem~\ref{thm:n9} ($P_9$). We first encode the ten contacts of a hypothetical ninth-order first-loss certificate as a finite family of integer phase sequences (Section~\ref{subsec:n9-setup}), then use five comparison polynomials and vertex contact budgets to narrow the candidates to $200$ sequences (Section~\ref{subsec:budgets}). Section~\ref{subsec:outer} works through a representative logarithmic growth comparison that eliminates $13$ sequences at once, and Section~\ref{subsec:n9-stages} outlines the remaining reductions together with the closed-interval cover for the final single-endpoint pair. For reference, Table~\ref{tab:n9-notation} collects the combinatorial and geometric terms introduced in this section.

\begin{table}[htbp]
\centering\small
\caption{Summary of notation and terminology used in Section~\ref{sec:n9}.}
\label{tab:n9-notation}
\begin{tabularx}{\textwidth}{@{}llX@{}}
\toprule
Term / symbol & Defined in & Meaning \\
\midrule
Phase index $r_i$ & Sec.~\ref{subsec:n9-setup} & Integer part of continuous phase of $b_*(\ii\sqrt{t_i})$ in units of $\pi/2$; determines vertex $uv$ \\
Denominator index & Sec.~\ref{subsec:n9-setup} & Phase cell of $a^{(i)}(\ii\sqrt{t_i})$, equal to $r_i+\sgn h_i$ \\
Types $R_\pm,Z,I,D$ & Sec.~\ref{subsec:n9-setup} & Endpoint pattern: all-interior (initial height $\pm$), origin-only, infinity-only, double-endpoint \\
Cuts $(p_1,p_2,p_3)$ & Eq.~\eqref{eq:cuts} & First indices where the three excess steps of $r_i-\beta_i$ occur ($10$ if unused) \\
Phase sequence & Sec.~\ref{subsec:n9-setup} & Digit string of $r_i$ at positive contacts after removing endpoint padding \\
Root band $m$ & Sec.~\ref{subsec:budgets} & Interval between matching roots of $F_\pm$ ($m=2k+1$) or $H_\pm$ ($m=2k+2$) \\
Forward/backward crossing & Sec.~\ref{subsec:budgets} & Contact with $h_i>0,r_i=m-1$ (forward) or $h_i<0,r_i=m$ (backward) at band $m$ \\
Reversed band & Sec.~\ref{subsec:budgets} & A root band with both a forward and a backward crossing, both strictly inside the band \\
\bottomrule
\end{tabularx}
\end{table}

\subsection{Three cuts in an alternating certificate}\label{subsec:n9-setup}

Suppose that a monic ninth-order box fails. Use Proposition~\ref{prop:loss} to include every available endpoint. The polynomials $F_\pm,H_\pm$ are quartics with positive leading coefficients. We have $\deg W\le4$ and $\deg V\le3$, the latter bound following from $a_9=1$.

Measure continuous phase along the positive imaginary axis in units of $\pi/2$ from the positive real axis. In radians, each Hurwitz root $\zeta$ contributes $-\Ree\zeta/|\ii\omega-\zeta|^2>0$ to the derivative with respect to $\omega$. Thus the phase of $b_*$ increases from $e$ to $9-f$. At an interior contact $t_i$ let $r_i$ be the integer part of this phase. Equation~\eqref{eq:contact} gives
\[
 a^{(i)}(\ii\sqrt{t_i})=\frac{\ii h_i}{\sqrt{t_i}}b_*(\ii\sqrt{t_i}).
\]
Nonnegativity keeps the phase difference in $[-1,1]$, so the denominator has index $r_i+\sgn h_i$. The signs of $X,C$ determine the vertex $(F_u,H_v)$ minimizing $XE_a+tCO_a$. Writing $uv$ for this vertex gives
\[
\begin{array}{c|cccc}
r_i\bmod 4&0&1&2&3\\ \hline
(\sgn X,\sgn C)&(+,+)&(-,+)&(-,-)&(+,-)\\
uv&--&+-&++&-+
\end{array}
\]
At a change from positive to negative height the index must increase, since equality would make the phase of the same vertex decrease.

Keep the ten indices $0,\ldots,9$. Pad a selected zero with $r_0=1$ and a selected infinity with $r_9=7$, for ordering only. Denote the two all-interior types by $R_+,R_-$ according to the initial height, and the origin, infinity and double-endpoint types by $Z,I,D$. The latter three start negative on the full ten rows. Write
\begin{equation}\label{eq:cuts}
 r_i=\beta_i+\sum_{j=1}^{3}\mathbf1_{\{p_j\le i\}},\quad
 \beta_i=\begin{cases}
 \lfloor(i+1)/2\rfloor & (R_+),\\
 1+\lfloor i/2\rfloor & (R_-,Z,I,D).
 \end{cases}
\end{equation}
Indeed $r_i-\beta_i$ is nonnegative and nondecreasing. The denominator phase indices lie between $0$ and $8$, so the final excess is at most three or two, respectively. Recording the first index at which each level of the excess is attained gives unique cuts $0\le p_1\le p_2\le p_3\le10$. Repetitions are allowed and unused cuts equal $10$. Require $p_3=10$ outside $R_+$, $p_1>0$ at a selected origin and $p_2<10$ at a selected infinity. The sequence of $r_i$ after removing the padding is the phase sequence.

For example, take type $D$ and cuts $(2,4,10)$. Starting from $1122334455$, add one from index $2$ onward and again from index $4$ onward to get $1133556677$. Removing the two endpoint entries gives $13355667$. Both occurrences of $5$ select $(F_+,H_-)$ and both occurrences of $6$ select $(F_+,H_+)$.

\subsection{Five comparison polynomials and vertex contact counts}\label{subsec:budgets}

Write $P_{uv}=XF_u+tCH_v$ for the four vertex pairing polynomials. Each interior contact is at least a double zero of the corresponding polynomial. To relate different vertices, take $A=F,B=H,U=X,T=tC$ or interchange $(A,U)$ and $(B,T)$. For $v\in\{-,+\}$ this gives four one-axis comparisons and one symmetric comparison
\begin{align}
 S_{A,v}&=UA_-A_++TB_v(A_-+A_+),\label{eq:side}\\
 J&=UA_-A_+(B_-+B_+)+TB_-B_+(A_-+A_+).\label{eq:joint}
\end{align}
Index roots by $k=0,1,2,3$. The $(k+1)$st roots of $A_\pm$ delimit band $m=2k+1$ for $F$ and $m=2k+2$ for $H$. Strict interlacing at all four corners separates the eight bands in order of $m$. Because $A_+(t)>A_-(t)$ for all $t>0$ while $A_\pm$ decreases through its odd-numbered roots (even $k$) and increases through its even-numbered roots (odd $k$), the left root of band $m$ comes from endpoint $\epsilon_k$, which is $-$ for even $k$ and $+$ for odd $k$, and the right root comes from the opposite endpoint.

\begin{figure}[htbp]
\centering
\begin{tikzpicture}[>=Stealth, font=\small]
  \draw[thick, ->] (0,0) -- (12.0,0) node[right] {$t>0$};
  \fill[blue!8] (1.9,-0.16) rectangle (9.9,0.16);
  \draw[thick, blue!60!black] (1.9,-0.30) -- (1.9,0.30);
  \draw[thick, blue!60!black] (9.9,-0.30) -- (9.9,0.30);
  \node[below, blue!60!black, font=\footnotesize] at (1.9,-0.32) {root of $A_{\epsilon_k}$ (left)};
  \node[below, blue!60!black, font=\footnotesize] at (9.9,-0.32) {root of $A_{-\epsilon_k}$ (right)};
  \fill[red!75!black] (4.1,0) circle (2.2pt);
  \fill[teal!75!black] (7.7,0) circle (2.2pt);
  \node[above, red!75!black, align=center, font=\footnotesize] at (4.1,0.28) {forward crossing $t_i$\\$h_i>0,\ r_i=m-1$};
  \node[above, teal!75!black, align=center, font=\footnotesize] at (7.7,0.28) {backward crossing $t_j$\\$h_j<0,\ r_j=m$};
  \draw[red!75!black, dashed] (4.1,-0.10) -- (4.1,-0.92);
  \node[below, red!75!black, align=center, font=\footnotesize] at (4.1,-0.92) {denom.\ index $m$\\(past left root)};
  \draw[teal!75!black, dashed] (7.7,-0.10) -- (7.7,-0.92);
  \node[below, teal!75!black, align=center, font=\footnotesize] at (7.7,-0.92) {denom.\ index $m-1$\\(before right root)};
  \draw[<->, blue!60!black, thin] (1.9,1.45) -- (9.9,1.45)
    node[midway, above, font=\footnotesize] {$A$-root band $m$ (reversed: $t_i<t_j$ strictly inside the band)};
\end{tikzpicture}
\caption{Geometry of a reversed $A$-root band $m$. The denominator phase index $m$ at the forward crossing forces $t_i$ to lie past the left root, while the denominator index $m-1$ at the backward crossing forces $t_j$ to lie before the right root; monotonicity of $r_i=m-1<m=r_j$ orders $t_i<t_j$.}
\label{fig:root-band}
\end{figure}
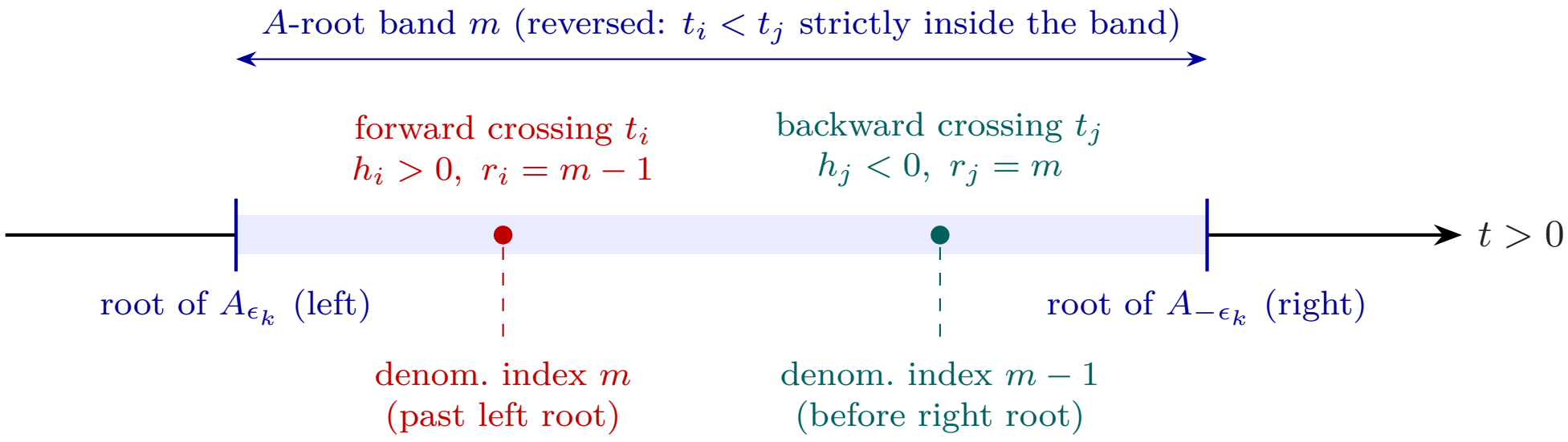

A \emph{forward crossing} of band $m$ has $h_i>0,r_i=m-1$, and a \emph{backward crossing} has $h_i<0,r_i=m$ (in both cases the band index is $m=r_i+\mathbf1_{\{h_i>0\}}$). Since the denominator phase index $r_i+\sgn h_i$ lies across band $m$, forward and backward crossings select the left and right roots of $A$, respectively. Call a band \emph{reversed} when both directions occur. Then the forward point is after the left root, the backward point is before the right root, and the phase indices order these two points strictly between the roots (Figure~\ref{fig:root-band}).

\begin{lemma}[Root counts]\label{lem:counts}
Let $N$ count reversed bands. For $N_{A,v}$ count the following events once per band:
\begin{itemize}
\item a reversed $A$ band whose two directions both select $B_v$,
\item a crossing of a $B$ band selecting $B_v$ (forward selects $\epsilon_k$, backward the opposite endpoint).
\end{itemize}
Then $N$, the four $N_{A,v}$ and the number of interior contacts at each corner are all at most $\lfloor(9-e-f)/2\rfloor$.
\end{lemma}
\begin{proof}
At a root of either $A$ endpoint, $TB_v$ is strictly positive since equality would give an axial contact excluded by Proposition~\ref{prop:loss}. Thus $S_{A,v}$ has the sign of the other $A$ endpoint, with opposite signs at the two roots. At a contact selecting $A_u,B_v$ we have
\[
 S_{A,v}=-UA_u^2,\qquad J=UA_u(A_{-u}B_v-A_uB_{-v}),
\]
where $-u$ denotes the opposite endpoint. The differences $A_{-u}-A_u$ and $B_{-v}-B_v$ have the signs of $U$ and $T$, respectively. Since $UA_u=-TB_v$, we get $\sgn J=\sgn(A_uB_v)$. At the two ends of an $F$ band the signs of $J$ are $+,-$, and on an $H$ band they are $-,+$. This follows from~\eqref{eq:joint} by counting the roots already crossed on the other axis. In a reversed band the two interior readings have the right and left endpoint signs, in that order. Hence $J$ has at least three roots there. The same holds for $S_{A,v}$ with the selected common $B_v$.

In the second event the denominator phase index places the point in a gap between $A$ bands, following the band of the same index for $A=F$ and preceding it for $A=H$. At both ends of the gap $S_{A,v}$ has the same sign. At the crossing, $U$ has the common sign of $A_\pm$ in the gap, so $-U$ has the opposite sign. This gives two more roots. A crossing in the first gap requires $e=0$ and uses $S_{H,v}(0)>0$. A crossing in the last requires $f=0$ and uses the positive leading term of $S_{F,v}$. The padding and mandatory steps rule out these crossings when the respective coefficient vanishes.

Consequently $S_{A,v}$ and $J$ have at least $4+2N_{A,v}$ and $8+2N$ distinct positive roots, respectively. Their degrees are at most $13-f$ and $17-f$, and the origin contributes at least $e$. Each vertex pairing polynomial has degree at most $9-f$, with at least $e$ zeros at the origin counted with multiplicity and at least a double zero at each interior contact. This proves the nine bounds.
\end{proof}

To reproduce the counts, loop over $p_3,p_2,p_1$ in~\eqref{eq:cuts} and impose the endpoint conditions. For each interior index mark its direction at level $r_i+\mathbf1_{\{h_i>0\}}$ and increment the corner count indexed by $r_i\bmod4$. Each band marked in both directions contributes one to $N$. In the first event for $N_{A,v}$ the common endpoint is $\epsilon_k$ for $A=F$ and its opposite for $A=H$. This gives the first three rows of Table~\ref{tab:n9-charts}.

In the example $13355667$, $e=f=1$ allows at most three interior contacts per vertex. The counts in the order $--,+-,++,-+$ are $(0,3,2,3)$. This sequence passes the initial tests but is excluded by the two-endpoint case of Proposition~\ref{prop:outer}.

\begin{table}[htbp]
\centering\small
\caption{Surviving ninth-order sequences. Each sequence is counted only at its first exclusion.}
\label{tab:n9-charts}
\begin{tabularx}{\textwidth}{@{}Xrrrrrr@{}}
\toprule
Conditions or comparisons applied & $R_+$ & $R_-$ & $Z$ & $I$ & $D$ & Total\\
\midrule
Endpoints and cuts & 286 & 66 & 55 & 55 & 45 & 507\\
Five polynomial root counts & 91 & 29 & 37 & 37 & 7 & 201\\
Contact counts at the four vertices & 91 & 29 & 37 & 37 & 6 & 200\\
\midrule
Four groups of value comparisons & 59 & 16 & 25 & 25 & 4 & 129\\
Tangents and two-interval secants for $D$ & 59 & 16 & 25 & 25 & 0 & 125\\
Root distances and endpoint comparisons & 24 & 8 & 15 & 15 & 0 & 62\\
Root order and minors after translation & 11 & 8 & 7 & 7 & 0 & 33\\
Secant and growth-ratio bounds for $R_-$ & 11 & 0 & 7 & 7 & 0 & 25\\
Joint comparisons at several roots & 1 & 0 & 2 & 2 & 0 & 5\\
Last sequence of type $R_+$ & 0 & 0 & 2 & 2 & 0 & 4\\
First single-endpoint pair & 0 & 0 & 1 & 1 & 0 & 2\\
Second single-endpoint pair & 0 & 0 & 0 & 0 & 0 & 0\\
\bottomrule
\end{tabularx}
\end{table}

\subsection{A growth bound excluding thirteen sequences}\label{subsec:outer}

We compare logarithmic growth between two contacts. Monicity enters through $\deg V\le3$.

\begin{proposition}\label{prop:outer}
A sequence of phase indices at positive contacts cannot contain two occurrences each of $1,5,6$. With both endpoints present, one $1$ followed by two occurrences each of $5$ and $6$ suffices. These tests eliminate $4,4,0,3,2$ entries in the five classes of Table~\ref{tab:n9-charts}.
\end{proposition}
\begin{proof}
Write $a<c<u<v<x<y$ for these contacts, omitting $a$ in the double-endpoint case. Let $w_j$ be the position at which the phase of the weak numerator reaches $j$, with $w_1=0$ if $e=1$. The roots of $X$ are $w_1,w_3,w_5,w_7$. The first two groups select $P=XF_++tCH_-$, the last pair $XF_++tCH_+$. Denote the roots of $F_+,H_+$ by $\alpha_j,\gamma_j$, indexed from one. Two contacts with the same phase index have negative then positive height. Thus the denominator phase indices at $x,y$ are $5,7$, and the one at $v$ is $6$. Interlacing and the phase indices give
\[
 \alpha_1<\gamma_1<\alpha_2<\gamma_2<\alpha_3<v<x
 <\gamma_3<\alpha_4<y<w_7<\gamma_4.
\]
The last inequality uses weakness at all frequencies. At $\gamma_4$ we have $X F_+>0$. Since $F_+>0$ there and $w_5<y<\gamma_4$, the last root of $X$ has already been crossed.

Put $L_z=\log |(y-z)/(x-z)|$ and $G(A)=\log|A(y)/A(x)|$. As a function of $z$, $L_z$ is strictly increasing on each exterior interval and strictly decreasing on $(x,y)$. Pairing the first two interlacing roots and using $L_{\alpha_3}<L_v$, $L_{\alpha_4}<L_{\gamma_3}$ and $L_{w_7}<L_{\gamma_4}$ gives
\[
 G(F_+)+L_{w_7}<G(H_+)+L_v.
\]
At $x,y$ we have $P=-tCV=XF_+V/H_+>0$. The nonnegative coefficients and cubic degree bound on $V$ give $V(y)/V(x)\le(y/x)^3$. Since $w_3,w_5<u$, we obtain
\begin{equation}\label{eq:outer}
 G(P)<L_{w_1}+2L_u+L_v+3L_0.
\end{equation}
Factor out $(t-c)^2(t-u)^2(t-v)^2$ from $P$, followed by $(t-a)^2$ or, with both endpoints present, by $t$. The remaining factor has degree at most one and is nonnegative on the positive half-line, hence nondecreasing. In the first case $w_1<a$ gives $2L_a>L_{w_1}$, and in the second $L_0=L_{w_1}$. Thus $G(P)\ge L_{w_1}+2(L_c+L_u+L_v)$ in both cases. Since $0<c<v<x$, we have $2L_c+L_v>3L_0$, contradicting~\eqref{eq:outer}.
\end{proof}

Monicity saves exactly one $L_0$ in this estimate. A positive quartic term in the odd width would give only $4L_0$ in~\eqref{eq:outer}, and the indicated root order would no longer ensure the contradiction.

\subsection{Remaining cases and the finite cover for the last pair}\label{subsec:n9-stages}

If $I_{uv}$ indexes the contacts at one corner, nonnegativity and tangency give
\begin{equation}\label{eq:factor}
 P_{uv}=XF_u+tCH_v
 =t^e\prod_{i\in I_{uv}}(t-t_i)^2 R_{uv},\qquad
 R_{uv}\ge0\ (t\ge0),\quad \deg R_{uv}\le9-e-f-2|I_{uv}|.
\end{equation}
The residual factors are linked by $P_{+v}-P_{-v}=XW$ and $P_{u+}-P_{u-}=tCV$. For instance, at a double zero $z>0$ of $P_{uv}$ the adjacent pairing polynomial $\widetilde P=P_{u,-v}$ satisfies
\[
 \frac{\widetilde P'(z)}{\widetilde P(z)}
 =\frac1z+\frac{C'(z)}{C(z)}+\frac{V'(z)}{V(z)},\qquad
 0\le \frac{zV'(z)}{V(z)}\le3.
\]
The last term is a weighted average of the degrees with weights $([t^j]V)z^j/V(z)$. For a change of even endpoint omit $1/z$ and replace $C,V,3$ by $X,W,4$.

\paragraph{Reductions in Table~\ref{tab:n9-charts} and verification scope.} The initial sieve (the first three rows of Table~\ref{tab:n9-charts}) is proved completely in Sections~\ref{subsec:n9-setup}--\ref{subsec:budgets}. All subsequent reductions use the cofactor factorization~\eqref{eq:factor}, logarithmic derivative bounds, and analytic comparisons of the same type as Proposition~\ref{prop:outer}. To keep the exposition readable, we do not write out every individual branch of the $200$ cases here; instead, we summarize the reduction stages and present the coordinate reduction and tail bound for the final single-endpoint pair below. Every individual case exclusion in Table~\ref{tab:n9-charts}, as well as the $32\,017$-leaf interval cover below, is machine-checked in the accompanying Lean~4 formalization.

In the pattern notation below, each index inside brackets occurs twice and each outside at least once. Apply the tests in four groups, (i)~$[126],[267]$, (ii)~$[156],[237],D\!:\!1[56],0[47]8$, (iii)~$[123]6,2[567]$ and (iv)~$[234]7,1[456]$. Counting only the first exclusion removes $18,31,10,12$ sequences, respectively, leaving $129$. Proposition~\ref{prop:outer} accounts for $13$ of the $31$ in the second group, including $13355667$.

For the four remaining cases of type $D$, divide the pairing by $t$ and compare logarithmic derivatives and values at two contacts for the degree-seven numerator $b_*/s$. Root distances and contact order reduce the list to $62$. For type $R_+$ we now translate squared frequency repeatedly, choosing a new critical family each time. Since the list is finite, some sequence must recur infinitely often. The remaining rows count the alternatives under this reduction.

The last five sequences are $0123355678$ in $R_+$ and two pairs, each listed in the order $Z,I$. Secant bounds and the order of the odd roots exclude $0123355678$. A degree-twelve comparison excludes $(122345567,123345667)$. We give the interval test for the last pair $(122445677,112344667)$ below.

\paragraph{Putting the two cases in the same coordinates.} Read the contacts in reverse order and replace each index $r$ by $8-r$, taking $112344667$ to $122445677$. For type $I$ this gives
\[
 F^\#_\pm=t^4H_\pm(1/t),\quad H^\#_\pm=t^4F_\pm(1/t),\quad
 X^\#=t^4C(1/t),\quad C^\#=t^4X(1/t),\quad P^\#_{uv}=t^9P_{vu}(1/t).
\]
Both cases now have a contact at zero. Dividing the pairing by $t$ gives multipliers $X/t,C$ or $X^\#/t,C^\#$ of degrees at most $3,4$, respectively.

Denote the positive contacts in order by $z,a,b,u,v,x,y,p,q$ and replace all positions by $(t-z)/(v-z)$, so $z=0,v=1$. Denote roots two and three of $F_-$ by $\xi,A$, roots three and four of $F_+$ by $k,N$, the first two of $H_-$ by $\alpha,\beta$ and the first three of $H_+$ by $\rho,\sigma,\gamma$. Let $h,j$ be the positions where the numerator phase before cancellation reaches $6,7$.

\paragraph{Bounding the last contact.} Root order gives $1<x<j<q$ and $1<k<h$. Upper and lower estimates of the same quadratic factor at $j$, followed by comparison of the two terminal vertices at $y,p,q$, give respectively
\begin{equation}\label{eq:tailinputs}
 (q-j)^2<j(j-x),\qquad 6(j-h)<5(q-j).
\end{equation}
Let $\delta$ be the difference between the first roots of $F_+$ and $F_-$. The fifth and sixth contact equations and nonnegative width coefficients yield $0<\delta<1$ and
\[
 2k-1<4\beta<4,\qquad
 \frac{1-\delta+\delta^2}{1-\delta^2}\frac{h-1}{h}
 <\frac{k}{q}\left(1-\frac{(q-k)(1-\beta)}{(k-1)\beta}\right)<\frac{k}{q}.
\]
Since $4(1-\delta+\delta^2)^2-3(1-\delta^2)^2=(1-4\delta+\delta^2)^2$, the first factor is at least $\sqrt3/2>0.866$. If $q\ge17/2$, then~\eqref{eq:tailinputs} gives
\[
 j>\frac{q^2}{2q-1},\qquad h>\frac{11j-5q}{6}>
 \frac{q(q+5)}{6(2q-1)}\ge\frac{153}{128}>\frac{239}{200}.
\]
Thus $7361(h-1)<1000kh$. On $[239/200,5/2]$ the concave quadratic $7361(h-1)-1000h^2$ is positive at both ends, contradicting $k<h$. For $h>5/2$ use $k<5/2$ instead. Hence $q<17/2$.

\paragraph{Interval test.} Put $E=N-1$ and use the seven coordinates
\[
 Q=q-1,\quad T=E/Q,\quad m=(k-1)/E,\quad S=E/(p-1),\quad
 D_*=(1-A)/(k-A),\quad \xi,\quad B=(\alpha+\beta-\rho-\sigma)/E .
\]
Root order and the width comparisons give $0<T<S<1$, $0<m<m+B<(\gamma-1)/E<1$ and $0<D_*,\xi<1$. Start from $[0,15/2]\times[0,1]^6$. For example, set $J=(j-1)/Q$. The bounds $j>q^2/(2q-1)$ and $j<p$ give
\[
 \frac{Q}{1+2Q}<J<\frac{T}{S}.
\]
Thus $Q\ge2$ and $S\ge3/4$ imply $T>3/10$, excluding the entire subregion where $T\le1/4$.

Each split gives two closed intervals sharing a boundary point. Up to five passes per box tighten the bounds using root distances, root order, contact values and secant slopes, rounding outward to multiples of $2^{-40}$. A missing finite slope bound leaves the branch open. Every update preserves all feasible points, yet each of the $32\,017$ leaves violates a necessary condition. Since the children cover their parent, induction up the tree excludes the initial box.

\begin{proof}[Proof of Theorem~\ref{thm:n9}]
If $P_9$ failed, Proposition~\ref{prop:loss}, \eqref{eq:cuts} and Lemma~\ref{lem:counts} would give a sequence surviving the initial tests in Table~\ref{tab:n9-charts}. The reductions and finite cover exhaust all such possibilities, proving $P_9$.
\end{proof}

\section{Descent from the monic ninth-order theorem}\label{sec:variable}

This section propagates the monic ninth-order theorem (Theorem~\ref{thm:n9}) down to all lower orders, both monic and variable-leading. The mechanism adjoins a sufficiently small fixed leading term $\varepsilon s^{n+1}$ to an order-$n$ Hurwitz box to form a monic order-$(n+1)$ box, then passes to a normalized limit as $\varepsilon\downarrow 0$; applying this to both the original box and its reversal controls both endpoints. An exact two-direction lifting criterion for an individual box is recorded in Appendix~\ref{sec:two-dir}.

\subsection{Descent from the next monic order}\label{subsec:lifting}

\begin{lemma}[Adjoining a fixed leading term]\label{lem:add}
Let $\mathcal J$ be a compact Hurwitz box of order $n$ with positive leading coefficient. For every sufficiently small $\varepsilon>0$ the box
\[
 \mathcal J_\varepsilon=\{a+\varepsilon s^{n+1}:a\in\mathcal J\}
\]
is Hurwitz. Division by $\varepsilon$ gives an independent monic box with the original active positions unchanged.
\end{lemma}
\begin{proof}
For large $|s|$ in the closed right half-plane, the real part of $a(s)/s^n$ is uniformly greater than $\ell_n/2$ and remains positive on adding $\varepsilon s$. On the remaining closed half-disk compactness gives a uniform positive lower bound for $|a(s)|$. A small perturbation therefore introduces no zero. The new interval is a singleton and all old endpoints are divided by one positive constant.
\end{proof}

Put $S^\#=\{n-j:j\in S\}$. Applying Lemma~\ref{lem:add} to both orientations controls the two endpoints.

\begin{theorem}[Descent from monic order $n+1$ to variable-leading order $n$]\label{thm:lifting}
Let $n \ge 3$ and let $S \subseteq \{0, \ldots, n\}$. Suppose every monic Hurwitz box of order $n+1$ whose active set is $S$ or $S^\#$ admits a common exact-degree-$(n+1)$ SPR numerator.
\begin{enumerate}[label=(\roman*)]
  \item If $n$ is even, then every variable-leading Hurwitz box $\boxK$ of order $n$ with $S(\boxK) = S$ admits a common exact-degree-$n$ SPR numerator. In particular,
  \begin{equation}\label{eq:even-lift}
    P_{2m+1} \implies V_{2m} \qquad (m \ge 1).
  \end{equation}
  \item If $n$ is odd and some Hurwitz box with active set $S$ has no strict solution, there is a critical box with the same active set and a Hurwitz weak numerator $b_*$ of degree $n$ with $b_{*,0},b_{*,n}>0$. Its certificate in Proposition~\ref{prop:loss} has $0<t_0<\cdots<t_n<\infty$ with heights alternating from negative to positive.
\end{enumerate}
\end{theorem}

\begin{proof}
Suppose a box $\boxK$ of support $S$ fails. Both axes are active. Take the critical box and certificate from Proposition~\ref{prop:loss}. Slightly widen both ends of every active interval of $\boxK$ to obtain a stable box $\mathcal J$, keeping all frozen coordinates fixed. By Lemma~\ref{lem:weak} there is no weak numerator of degree at most $n$ on $\mathcal J$, since shrinking back would solve $\boxK$ strictly.

Apply Lemma~\ref{lem:add} to $\mathcal J$. Take strict solutions of the normalized lifted boxes by hypothesis, normalize their coefficient vectors to unit norm and pass to a subsequence as $\varepsilon\downarrow0$. The limit $g$ is nonzero with nonnegative pairings on $\mathcal J$. It must have degree $n+1$ and positive leading coefficient. For each $a\in\mathcal J$, the quotient $g/a$ is a pointwise limit in the open right half-plane of quotients with positive real part. Its real part is nonnegative and, since it is nonconstant, positive. The boundary derivative argument of Lemma~\ref{lem:weak} rules out nonzero imaginary-axis zeros. Strict inclusion on the active coordinates gives $h_iD_g(t_i)>0$ at each positive contact of the critical box.

If $f=1$, then $\deg D_g\le n-1$. At a selected origin $D_g(0)=-b_{*,1}g(0)\le0$. Comparing the highest coefficients of the two nonnegative pairings gives, for each critical member,
\[
 \frac{b_{*,n-2}}{b_{*,n-1}}\le\frac{a_{n-1}}{a_n}
 \le\frac{[s^n]g}{[s^{n+1}]g},\qquad
 [t^{n-1}]D_g=b_{*,n-1}[s^n]g-b_{*,n-2}[s^{n+1}]g\ge0 .
\]
The compactified $D_g$ thus has a nonnegative product with the multiplier at each node and a positive product at interior nodes. This contradicts the interpolation relation in Proposition~\ref{prop:loss}. Hence $f=0$ and all nodes are finite. Now $[t^n]D_g=b_{*,n}[s^{n+1}]g>0$. If the last height were negative, every summand $D_g(t_i)/\prod_{j\ne i}(t_i-t_j)$ in the Lagrange formula for this coefficient would be nonpositive and the interior terms negative.

Take a separate lifted limit on $\mathcal J^\#$ and use the reversal of the original certificate. Reversal preserves stability and carries~\eqref{eq:rows} to a positive dependence by reversing the coefficient columns. It reverses the node order and changes the signs of the heights. Thus $e=0$ and the original first height is negative. Alternation from negative to positive in $n+1$ rows forces $n$ odd, proving both assertions. The quadratic construction below covers $m=1$ in~\eqref{eq:even-lift}.
\end{proof}

\subsection{The two odd steps}\label{subsec:oddsteps}

\begin{proposition}\label{prop:oddsteps}
The implications $P_8\Rightarrow V_7$ and $P_6\Rightarrow V_5$ hold.
\end{proposition}
\begin{proof}
Let $n=2m+1\in\{5,7\}$ and suppose $P_{n+1}$ holds but $V_n$ fails. Theorem~\ref{thm:lifting}(ii) gives a Hurwitz weak numerator $b_*$ of degree $n$ with contacts at $0<t_0<\cdots<t_n$ whose heights alternate from negative to positive.

As in Section~\ref{subsec:n9-setup}, let $r_i$ be the phase index of $b_*$ at $t_i$. The denominator index is $r_i+(-1)^{i+1}$, so $r_0\ge1$ and $r_{2m+1}\le 2m-1$. The indices are nondecreasing and increase strictly after each positive height. Hence
\begin{equation}\label{eq:odd-cells}
  r_i = 1 + \lfloor i/2 \rfloor + d_i, \qquad
  0 \le d_0 \le d_1 \le \cdots \le d_{2m+1} \le m - 2.
\end{equation}
Each nonnegative vertex pairing polynomial has degree $2m+1$. It is the phase index $r_i$ that selects the minimizing corner, as in Section~\ref{subsec:n9-setup}. Every positive contact contributes at least a double zero, so each residue class of $r_i$ modulo four occurs at most $m$ times.

\emph{Order $n = 5$ ($m = 2$).}
Equation~\eqref{eq:odd-cells} leaves only $112233$. Let $\alpha_1<\alpha_2$ and $\beta_1<\beta_2$ be the roots of $F_-$ and $F_+$, respectively. Take $T=S_{F,+}$ from~\eqref{eq:side}, with $[t^7]T>0$. The last four contacts select $H_+$ and have denominator indices $1,3,2,4$. The sign rules in the proof of Lemma~\ref{lem:counts} give
\[
\begin{array}{c|ccccccccc}
  t & \alpha_1 & \beta_1 & t_2 & \beta_2 & t_3 & t_4 & \alpha_2 & t_5 & +\infty \\ \hline
  \sgn T(t) & + & - & + & - & + & - & + & - & +
\end{array}
\]
Eight sign changes contradict $\deg T=7$.

\emph{Order $n = 7$ ($m = 3$).}
By~\eqref{eq:odd-cells}, the sequence $d_i$ can jump from zero to one at most once. A first jump at any $i\in\{2,\ldots,6\}$ gives $r_0=r_1=1$ and $r_6=r_7=5$. All four contacts select $(F_+,H_-)$ because $X<0$ and $C>0$. Four double roots are impossible in degree seven. The remaining sequences are $11223344$, $11223345$, $12334455$ and $22334455$. Reversal sends $r_i$ to $6-r_{7-i}$ and preserves the negative initial sign after reversing the order and changing the signs. It pairs $12334455$ with $11223345$ and $22334455$ with $11223344$. Both reversed widths have degree at most three.

Normalize $b_*$ to be monic. Write the roots of $X,C$ as $\xi_1<\eta_1<\xi_2<\eta_2<\xi_3<\eta_3$ and those of $F_+,H_+$ as $f_1<g_1<f_2<g_2<f_3<g_3$, with $\xi_i,f_i$ the roots of $X,F_+$, respectively. Put $Q=P_{++},L=P_{+-},M=P_{-+}$, so $Q-L=tCV$ and $Q-M=XW$. In both sequences the first six contacts $a<B<u<v<e<f$ select $L,L,Q,Q,M,M$ with denominator indices $0,2,1,3,2,4$. Thus
\[
  \xi_1 < a < f_1 < B < \eta_1 < u < f_2 < v < \xi_2 < e < g_2 < f < \eta_2, \qquad u < g_1 < v.
\]
Both sequences give the same bound. Put $z=f_3$, $A=tC$ and $m_Q=[t^7]Q>0$. At $\eta_2,\eta_3$ we have $Q=XF_+>0$, since a common zero of $Q,L$ would be double whereas $AV$ has a simple zero there. Thus $\eta_2<z<\eta_3$. Write
\[
 D(t)=\frac{Q(t)}{A(t)(t-u)(t-v)},\qquad
 R(t)=\frac{X(t)}{A(t)}=\sum_{s\in\{0,\eta_1,\eta_2,\eta_3\}}\frac{\rho_s}{t-s}.
\]
Interlacing gives $\rho_s>0$. Since $u,v$ are double zeros of $Q$, the polynomial part of $D$ has slope $-m_Q$ and its residue at $s$ is $\rho_s F_+(s)/((s-u)(s-v))$. In $D(B)-D(z)$ cancel the factor $z-s$ of $F_+(s)$. Since $u<f_2<v$, the ratio $(f_2-s)/((u-s)(v-s))$ is a convex combination of $1/(u-s)$ and $1/(v-s)$. For $d=u,v$,
\[
 \sum_s\frac{\rho_s(f_1-s)}{(B-s)(d-s)}
 = R(d)+\frac{B-f_1}{d-B}\bigl(R(d)-R(B)\bigr)>0,
\]
since $R(B)<0<R(d)$. Using $L(B)=0$, $L(z)\ge0$ and $A(z)>0$ now gives
\begin{equation}\label{eq:seventh-bound}
 \frac{V(B)}{(u-B)(v-B)}=D(B)>m_Q(z-B)+D(z)>
 \frac{V(z)}{(z-u)(z-v)} .
\end{equation}

\emph{Sequence $11223344$.} Write $Q=m_Q(t-u)^2(t-v)^2H(t)$ with $H$ monic cubic. Bound~\eqref{eq:seventh-bound} and tangency of $Q/(tC)$ to $V$ at $a,B$ imply that $H$ increases strictly on $[a,\infty)$. Yet $M(e)=M(f)=0$ and the late root order give $a<g_2<\eta_2$ and $H(\eta_2)<H(g_2)$, a contradiction.

\emph{Sequence $11223345$.} The last contact $w$ satisfies $z<w<\eta_3$, so $L=\lambda(t+\beta)(t-a)^2(t-B)^2(t-w)^2$ with $\lambda,\beta>0$. Applying the cubic width comparison in the coordinate $(t-B)/(w-t)$ to the double zeros of $Q=L+AV$ at $u,v$ gives
\[
 \frac{V(u)}{(u-B)(w-u)}<\frac{V(v)}{(v-B)(w-v)}.
\]
Since $u<v<z<w$, replacing $w$ by $z$ multiplies the right side by $(w-v)/(z-v)$ and the left by the smaller factor $(w-u)/(z-u)$. With $J(t)=V(t)/((t-B)(z-t))$, expansion of the cubic gives
\[
 \frac{V(z)}{(z-u)(z-v)}-D(B)
 =(z-B)\left(\frac{J(v)-J(u)}{v-u}+[t^3]V\right)>0,
\]
contradicting~\eqref{eq:seventh-bound}.

\end{proof}

\subsection{Completing the descent}\label{subsec:V0-V8}

\begin{theorem}[Variable-leading synthesis for $0 \le n \le 8$]\label{thm:V-le-8}
For every $0\le n\le8$, $V_n$ holds.
\end{theorem}

\begin{proof}
Restriction to the singleton leading interval $[1,1]$ gives $V_j\Rightarrow P_j$ for every $j$. Starting with Theorem~\ref{thm:n9}, use Theorem~\ref{thm:lifting}(i) at $8,6,4$ and Proposition~\ref{prop:oddsteps} at $7,5$. In order, the implications are
\begin{equation}\label{eq:descent}
 P_9\Rightarrow V_8\Rightarrow P_8\Rightarrow V_7\Rightarrow P_7
 \Rightarrow V_6\Rightarrow P_6\Rightarrow V_5\Rightarrow P_5\Rightarrow V_4\Rightarrow P_4 .
\end{equation}
For orders zero, one and two take $1,\ 1+s,\ 1+Bs+s^2$, respectively, with $B>(u_0+u_2)/\ell_1$. At order three, stability of the vertex $(u_0,\ell_1,\ell_2,u_3)$ gives $\ell_1\ell_2>u_0u_3$. Choose $u_0/\ell_1<q<\ell_2/u_3$ and set $b(s)=\varepsilon+qs+s^2+\varepsilon s^3$. Then the polynomial
\[
  \Phi_a(b; t) = \varepsilon a_0 + (q a_1 - a_0 - \varepsilon a_2)t + (a_2 - q a_3 - \varepsilon a_1)t^2 + \varepsilon a_3 t^3
\]
has four positive coefficients uniformly over the family for sufficiently small $\varepsilon>0$.
\end{proof}

\section{From a ninth-order obstruction to all higher orders}\label{sec:negative}
\subsection{An integer box and six symmetrized tests}\label{subsec:n9-counter}

\begin{proof}[Proof of Theorem~\ref{thm:n9-counter}]
Reflect the intervals in Table~\ref{tab:n9-box} by $j\leftrightarrow9-j$, keeping all coefficients independent. This gives the core box $\boxK_{S_0}$ with $S_0=\{0,1,4,5,8,9\}$. For $S\supseteq S_0$, widen each interval indexed by $S\setminus S_0$ by one unit at each end to obtain $\boxK_S$. By inclusion it suffices to prove stability of the largest box $\boxK_{\{0,\ldots,9\}}$ and infeasibility on the smallest box $\boxK_{S_0}$.

\begin{table}[htbp]
\centering
\caption{Core integer endpoints. Indices $j$ and $9-j$ have the same interval.}
\label{tab:n9-box}
\begin{tabular}{@{}rrr@{}}
\toprule
Index $j$ & Lower endpoint $\ell_j^{\circ}$ & Upper endpoint $u_j^{\circ}$ \\
\midrule
0 & $10$ & $143\,990$ \\
1 & $2\,015\,010$ & $22\,463\,990$ \\
2 & $156\,000\,000\,000$ & $156\,000\,000\,000$ \\
3 & $2\,016\,000\,000\,000$ & $2\,016\,000\,000\,000$ \\
4 & $1\,000\,000\,000\,000\,000$ & $12\,000\,000\,000\,000\,000$ \\
\bottomrule
\end{tabular}
\end{table}

\emph{Step 1: Hurwitz stability of $\boxK_{\{0, \ldots, 9\}}$.}
Set $D=10^6$. Maximizing or minimizing each term over the largest box gives Table~\ref{tab:n9-stab}. For example, $E_a(1/D)\le u_0-\ell_2/D+u_4/D^2-\ell_6/D^3+u_8/D^4<-10$.

\begin{table}[htbp]
\centering
\caption{Uniform Hermite--Biehler sign table for $E_a(t)$ and $O_a(t)$ across $\boxK_{\{0, \ldots, 9\}}$ ($D = 10^6$). Blank entries are not required.}
\label{tab:n9-stab}
\begin{tabular}{@{}lccccccccc@{}}
\toprule
$t$ & $0$ & $1/D$ & $12/D$ & $156/D$ & $1$ & $D/156$ & $D/12$ & $D$ & $10^{11}$ \\
\midrule
$\sgn E_a(t)$ & $+$ & $-$ & $-$ & $+$ & $+$ & $-$ & $-$ & $+$ & \\
$\sgn O_a(t)$ &     & $+$ & $-$ & $-$ & $+$ & $+$ & $-$ & $-$ & $+$ \\
\bottomrule
\end{tabular}
\end{table}

On the eight successive intervals in Table~\ref{tab:n9-stab}, $E_a$ and $O_a$ change sign in turn. Both are quartics, so each has four simple positive roots and the roots strictly interlace. Since $E_a(0),O_a(0)>0$, the Hermite--Biehler theorem~\cite{Holtz2003} gives Hurwitz stability of the largest box.

\emph{Step 2: Six symmetrized frequency tests on $\boxK_{S_0}$.}
For $\sigma,\tau\in\{\mathrm L,\mathrm U\}$ let $a^{(\sigma\tau)}$ use endpoint $\sigma$ for every even coefficient and $\tau$ for every odd coefficient. Here $\mathrm L$ denotes the lower endpoint and $\mathrm U$ the upper. The symmetry of the core intervals gives $a^\#\in\boxK_{S_0}$ whenever $a\in\boxK_{S_0}$.

Consider any real numerator $b(s) = \sum_{j=0}^9 b_j s^j$ together with an optional Laurent extension $l s^{-1} + r s^{10}$ satisfying $d \coloneqq l + r \ge 0$. At any squared frequency $t > 0$, the cleared extended pairing is
\[
  \Psi_a(b, l, r; t) \coloneqq \Phi_a(b; t) - l\,O_a(t) - r\,t^5 E_a(t).
\]
Adding the evaluation at $(a, t)$ to $t^9$ times the evaluation at $(a^\#, t^{-1})$ yields the symmetrized identity
\begin{equation}\label{eq:sym-pair}
  \Psi_a(b, l, r; t) + t^9 \Psi_{a^\#}(b, l, r; t^{-1})
  = \Phi_a(b + b^\#; t) - d\,\bigl(O_a(t) + t^5 E_a(t)\bigr),
\end{equation}
which depends on $b$ only through the five sums $y_j=b_j+b_{9-j}$ for $0\le j\le4$.

Apply~\eqref{eq:sym-pair} to the six pairs $(a^{(i)},t_i)$ in Table~\ref{tab:n9-tests}. The row $t_0=1$ uses one frequency and the other five rows use two each. With $E_i=E_{a^{(i)}}(t_i)$ and $O_i=O_{a^{(i)}}(t_i)$, define the $6\times5$ matrix $M$ by
\[
  M_{ij} = c_{i,j} + c_{i,9-j} \quad (0 \le j \le 4), \qquad
  c_{i, 2k} = (-t_i)^k E_i, \qquad c_{i, 2k+1} = (-t_i)^k t_i O_i,
\]
and the extra column $w_i \coloneqq O_i + t_i^5 E_i$.

\begin{table}[htbp]
\centering
\caption{The six symmetrized test pairs $(a^{(i)}, t_i)$ on $\boxK_{S_0}$ ($D = 10^6$).}
\label{tab:n9-tests}
\begin{tabular}{@{}ccccccc@{}}
\toprule
Row $i$ & $0$ & $1$ & $2$ & $3$ & $4$ & $5$ \\
\midrule
$t_i$ & $1$ & $0.01/D$ & $0.99/D$ & $12.02/D$ & $90/D$ & $400/D$ \\
Vertex (even, odd) & LL & LL & UL & UU & LU & LU \\
\bottomrule
\end{tabular}
\end{table}

The six values in~\eqref{eq:sym-pair} form $My-dw$. Let $\Delta_i$ be the determinant obtained by deleting row $i$ of $M$ for $0\le i\le5$, and let $\Delta_6=\det[M\mid w]$. Exact rational arithmetic gives $m_i<10^{-e_i}\Delta_i<m_i+1$ with
\[
\begin{array}{c|rrrrrrr}
 i&0&1&2&3&4&5&6\\ \hline
 e_i&-4&21&21&19&15&13&27\\
 m_i&-760&136&-156&519&-863&250&275
\end{array}
\]
Set $\lambda_i=(-1)^{i+1}\Delta_i>0$ for $0\le i\le5$. Expansion along the last column gives $\det[M\mid x]=\lambda^{\mathsf T}x$, so $\lambda^{\mathsf T}M=0$ and $\lambda^{\mathsf T}w=\Delta_6>0$. If $d\ge0$ and $My-dw\ge0$, then
\begin{equation}\label{eq:weighted-tests}
 0\le\lambda^{\mathsf T}(My-dw)=-d\Delta_6\le0 .
\end{equation}
Thus $d=0$. The positive weights force $My=0$, and $\Delta_0\ne0$ gives $y=0$. In particular, the six values cannot all be positive. This excludes every stated extension, including ordinary numerators with $l=r=0$. Taking $l=0,r>0$ or $r=0,l>0$ also gives $H(\boxK_S)=L(\boxK_S)=\varnothing$ (with the auxiliary cones $H,L$ from Appendix~\ref{sec:two-dir}).
\end{proof}

\subsection{Propagation of the same obstruction}\label{subsec:ascent}

Strict infeasibility alone need not survive passage to a limit. For a stable box $\mathcal J$ of order $d$ with positive leading coefficient, define $\mathcal B_d(\mathcal J)$ by
\begin{equation}\label{eq:block}
 \left.
 \begin{array}{c}
 g\in\R[s],\quad \deg g\le d+1,\quad g_j\ge0\ \text{for every }j\\
 \Phi_a(g;t)\ge0\quad (a\in\mathcal J,\ t\ge0)
 \end{array}
 \right\}\ \Longrightarrow\ g=0 .
\end{equation}
By the minimum principle in the right half-plane, any strict solution of degree $d$ is Hurwitz with positive leading coefficient. Its coefficients are therefore positive, so this property excludes it.

\begin{lemma}[Weak exclusion by the six tests]\label{lem:seed}
For every $S\supseteq S_0$, $\mathcal B_9(\boxK_S)$ holds.
\end{lemma}
\begin{proof}
Write $g=b+rs^{10}$ with $\deg b\le9$ and $r\ge0$. On the core box, \eqref{eq:sym-pair} with $l=0$ gives $My-rw\ge0$. By~\eqref{eq:weighted-tests} and its consequence, $r=0$ and $b_j+b_{9-j}=0$ for $0\le j\le4$. Nonnegativity of the coefficients now gives $g=0$.
\end{proof}

\begin{lemma}[Propagation of weak exclusion]\label{lem:propagate}
If $\mathcal B_d(\mathcal J)$ holds, then $\mathcal B_{d+1}(\mathcal J_\varepsilon)$ holds for the boxes of Lemma~\ref{lem:add} for all sufficiently small $\varepsilon>0$. This remains true after division by $\varepsilon$.
\end{lemma}
\begin{proof}
First increase the test degree on the old box to $d+2$. For $\deg g\le d+2$,
\[
 \deg_t\Phi_a(g;t)\le d+1,\qquad
 [t^{d+1}]\Phi_a(g;t)=-a_d g_{d+2}.
\]
Only the pair of highest possible powers contributes, with a minus sign because the exponents differ by two. Nonnegativity on the half-line, $a_d>0$ and $g_j\ge0$ force $g_{d+2}=0$. Equation~\eqref{eq:block} now gives $g=0$.

Otherwise choose $\varepsilon_\nu\downarrow0$ with nonzero witnesses $g^{(\nu)}$ on the extended boxes. Normalize their coefficient sums to one and pass to a subsequence in the same compact simplex. The limit $g$ still has coefficient sum one. For every fixed $a\in\mathcal J$ and finite $t\ge0$, the same subsequence gives
\[
 0\le\Phi_{a+\varepsilon_\nu s^{d+1}}(g^{(\nu)};t)
 \longrightarrow\Phi_a(g;t).
\]
This contradicts the strengthened exclusion on the old box. Lemma~\ref{lem:add} ensures stability. Scaling all denominators by a common positive constant scales every pairing by that constant.
\end{proof}

\begin{proof}[Proof of Theorem~\ref{thm:classification}]
Theorem~\ref{thm:n9}, the chain~\eqref{eq:descent} and the explicit low-order constructions give all positive cases. Theorem~\ref{thm:n9-counter} gives $\neg V_9$. Start from the core in Lemma~\ref{lem:seed} and repeatedly apply Lemma~\ref{lem:propagate}, adjoining a fixed positive leading term and normalizing the whole box at each step. This gives a monic counterexample at every order $n\ge10$ with the same six active positions $0,1,4,5,8,9$. Thus $\neg P_n$, and $V_n\Rightarrow P_n$ gives $\neg V_n$. If a genuinely varying leading coefficient is desired, slightly widen $[1,1]$ while preserving strict stability. Retaining the original slice preserves failure.
\end{proof}

\section{Conclusion and open problems}\label{sec:conclusion}
We have determined the sharp order thresholds for robust equal-degree SPR synthesis over interval polynomial families: order nine for a fixed positive leading coefficient, and order eight when the leading coefficient varies independently in a positive interval. Order nine is thus the unique order at which the two problems separate. On the positive side, applying the lifting limit to both a box and its reversal controls the two endpoints of a first-loss certificate, allowing the monic ninth-order theorem to descend to all lower orders. On the negative side, the six symmetrized frequency tests rule out not only strict solutions on the ninth-order core box, but all weak solutions in the nonnegative coefficient cone, so adjoining fixed leading terms propagates the counterexample to every order $n\ge10$.

A remaining question concerns the least number $\mu_n$ of active coefficients in a failing variable-leading family of order $n\ge9$. The fixed-axis lemma gives $\mu_n\ge2$, and the construction here gives $\mu_n\le6$ uniformly. Sparse examples with active sets $\{0,1,4,5,8\}$ at order ten and $\{2,5,6,9\}$ at order eleven motivate the question whether $\mu_n=\max(4,15-n)$ for all $n\ge9$. A second question is whether the growth comparison of Proposition~\ref{prop:outer} can be extended to replace the finite covers by a small number of analytic inequalities.

\appendix

\section{Outline of an independent eighth-order proof}\label{sec:n8}
Equation~\eqref{eq:descent} gives $P_8$. A direct approach uses nine contacts. Starting from a monic eighth-order family without a strict solution, widen all eight lower intervals slightly and take the critical family of Proposition~\ref{prop:loss}. Both $W$ and $V$ have degree at most three.

\paragraph{Uniqueness up to scale.} For any weak numerator the nine rows in~\eqref{eq:rows} have nonnegative values with weighted sum zero. Each row must therefore vanish. By the interpolation argument in Proposition~\ref{prop:loss}, any eight rows are independent. Their common nullspace is one-dimensional, and positive leading coefficients make all weak numerators positive multiples of one another. If two vertices were strict at all positive frequencies, the other two could supply at most $2\lfloor(8-e-f)/2\rfloor$ interior contacts, fewer than the required $9-e-f$.

\paragraph{Endpoints and cuts.} Index only the positive contacts, starting at zero. Use the bases in~\eqref{eq:cuts} according to the first interior sign, adding one when zero is selected. Of the two cuts $(p,q)$, an unused cut equals the number of positive contacts. Sign changes, contact counts and comparisons of adjacent vertices eliminate the two-endpoint case and leave only $(1,4)$ at the origin. Contacts $2,3,6,7,8$ in increasing positive frequency have indices $3,3,6,6,7$, all selecting $H_+$. After division by $t$, the polynomials $P_{-+}/t$ and $P_{++}/t$ have three and two prescribed double roots, leaving factors of degrees at most one and three. Substitution in the difference $XW/t$ and comparison at the three positive roots of $X/t$ exclude this case. Thus $b_*(0)>0$. There remain two cases at infinity and $22$ cases of each initial sign with only interior contacts.

\paragraph{Why $41$ cases suffice.} If a certificate at infinity or with negative initial height occurs, use its list directly. Otherwise shift the origin of squared frequency to the right by $\tau$, where $0<\tau$ is less than the first root of $F_-$. Use the intervals
\[
 [F_-(t+\tau),\,F_-(t+\tau)+\lambda W(t+\tau)],
 \qquad [H_-(t+\tau),\,H_+(t+\tau)],\quad 0\le\lambda\le1 .
\]
Translation preserves the nonnegative width coefficients, hence gives independent coefficient intervals. The root bands remain interlaced, preserving stability. At $\lambda=0$ the even part is fixed. At $\lambda=1$ the weighted relation on the original contacts excludes a strict solution. Increase $\lambda$ to first loss and repeat, letting the total shift approach the first root of the original $F_-$. Some cut pair recurs infinitely often.

The following five pairs cannot recur.
\[
 (0,6),\ (0,7),\ (1,5),\ (1,6),\ (1,7).
\]
For each pair, $S_{F,+}$ alternates in sign at thirteen ordered points from zero to the largest root of $F_-$. The second point is the first root of $F_+$. All twelve roots therefore lie in the intervening gaps. Pass to a convergent subsequence of unit weak numerators. The limiting comparison polynomial is nonzero and the roots stay bounded, so its leading coefficient stays positive. In the limit $F_-(0)=0$ and
\[
 S_{F,+}'(0)=F_+(0)\lim_{t\downarrow0}P_{-+}(t)/t\ge0.
\]
If the second point stays away from zero, the limiting polynomial has a simple root at zero and eleven positive roots, giving a negative derivative at zero. Yet the retained even width has a positive limit at zero, so $F_+(0)>0$ and its first root cannot approach zero. This leaves $2+22+(22-5)=41$ cases.

\paragraph{Last five cases.} Root order and bounds on the factors remaining after division by the contact squares exclude both cases at infinity and $34$ interior cases. Reversing the last negative case $(3,7)$ changes $112344567$ to $012334566$ and the even width to $t^4 W(1/t)$, retaining its possible quartic term. Closed interval subdivisions exclude the positive cases $(4,6),(4,8)$. For $(2,6),(3,6)$ take limits along the recurring subsequence. The former uses root order, the latter secant comparisons after reversal for normalized lengths below and above $4/5$, with equality in the second case. These exclusions rule out the nine contacts required by Proposition~\ref{prop:loss}.

\section{Exact two-direction criterion and even-order decoupling}\label{sec:two-dir}

Section~\ref{sec:variable} uses lifting limits to propagate universal existence statements downward in order. For an individual Hurwitz box $\boxK$, this appendix characterizes equal-degree SPR solvability directly in terms of two degree-$(n+1)$ auxiliary cones; when $n$ is even, the two conditions decouple completely.

Let $\mathcal D_{n+1}$ consist of real polynomials of degree $n+1$ with positive leading coefficient and positive values on $[0,\infty)$. Define two sets of auxiliary numerators
\begin{equation}\label{eq:HL-cones}
  \begin{aligned}
    H(\boxK) &\coloneqq \bigl\{ h \in \mathcal{D}_{n+1} : \forall\,a \in \boxK,\ \forall\,\omega \in \R,\ \Phi_a(h; \omega^2) > 0 \bigr\}, \\
    L(\boxK) &\coloneqq \bigl\{ p \in \mathcal{D}_{n+1} : \forall\,a \in \boxK,\ \forall\,\omega \ne 0,\ \Phi_{sa}(p; \omega^2) > 0 \bigr\}.
  \end{aligned}
\end{equation}
Notice that $h \in H(\boxK)$ allows the ratio $h(s)/a(s)$ to have a linear polynomial part with positive slope at $\infty$, whereas $p \in L(\boxK)$ corresponds to an improper rational numerator $p(s)/s$ with a simple pole at $s = 0$.

\begin{theorem}[Two-direction synthesis criterion]\label{thm:two-dir}
Let $\boxK$ be a Hurwitz box of order $n \ge 0$ with $\ell_n > 0$, and fix any real number $r > 0$. The following are equivalent:
\begin{enumerate}[label=(\roman*)]
  \item $\boxK$ admits a common exact-degree-$n$ SPR numerator $b$;
  \item there exist $h \in H(\boxK)$ and $p \in L(\boxK)$ such that
  \begin{equation}\label{eq:two-dir-eq}
    p(r) = r\,h(r), \qquad p(-r) + r\,h(-r) < 0;
  \end{equation}
  \item there exist $h \in H(\boxK)$ and $p \in L(\boxK)$ such that
  \begin{equation}\label{eq:two-dir-ratio}
    \frac{h(-r)}{h(r)} + \frac{p(-r)}{p(r)} < 0.
  \end{equation}
\end{enumerate}
\end{theorem}

\begin{proof}
Since $p(r), h(r) > 0$, (ii) and (iii) differ only by scaling $p$ by the positive constant $r h(r)/p(r)$.

(ii) $\implies$ (i). Let $D_{p,h}(x)=p(x)h(-x)+p(-x)h(x)$. Since $D_{p,h}(0)>0$ and $D_{p,h}(r)=h(r)(rh(-r)+p(-r))<0$, choose a root $u\in(0,r)$. Set
\begin{equation}\label{eq:b-factor}
  c \coloneqq \frac{u\,p(u)}{h(u)} > 0, \qquad
  b(s) \coloneqq \frac{s\,p(s) - c\,h(s)}{s^2 - u^2}.
\end{equation}
The numerator vanishes at $u$ by definition and at $-u$ since $-up(-u)-ch(-u)=-uD_{p,h}(u)/h(u)=0$. Thus $b$ is a polynomial of degree $n$ with positive leading coefficient. On the imaginary axis,
\begin{equation}\label{eq:paired-cancel}
  (\omega^2 + u^2)\,\Phi_a(b; \omega^2)
  = \Phi_{sa}(p; \omega^2) + c\,\Phi_a(h; \omega^2).
\end{equation}
The first term is nonnegative and the second strictly positive, proving~\eqref{eq:target}.

(i) $\implies$ (ii). For a strict solution $b$, the minimum principle applied to $b/a$ in the right half-plane shows that $b$ is Hurwitz with positive leading coefficient. All its coefficients are positive. Set
\[
  f(s) \coloneqq \frac{2s}{r} + \left(\frac{s}{r}\right)^{n+1}, \qquad
  g(s) \coloneqq r + 2s, \qquad
  h(s) \coloneqq b(s) + \delta f(s), \qquad
  p(s) \coloneqq s\,b(s) + \delta g(s)
\]
for $\delta > 0$. Then $h, p \in \mathcal{D}_{n+1}$, $f(r) = 3$, $g(r) = 3r$, $f(-r) \le -1$, and $g(-r) = -r$, so $p(r) = r h(r)$ and $p(-r) + r h(-r) = \delta\bigl(g(-r) + r f(-r)\bigr) \le -2r\delta < 0$. Finally, in the compactified coordinate $t/(1+t) \in [0, 1]$, $\Phi_a(b; t)/(1+t)^n$ has a strictly positive minimum on $\boxK \times [0, 1]$, whereas $\Phi_a(f; t)$ and $\Phi_{sa}(g; t)/t$ are polynomials in $t$ of degree at most $n$ (since $\deg a = n$ and $\Phi_{sa}(g; 0) = 0$) and are therefore bounded after dividing by $(1+t)^n$. Thus a single sufficiently small $\delta > 0$ gives $h \in H(\boxK)$ and $p \in L(\boxK)$.
\end{proof}

\begin{corollary}[Even-order decoupling]\label{cor:even-decouple}
If $n \ge 0$ is even, then a Hurwitz box $\boxK$ of order $n$ admits a common exact-degree-$n$ SPR numerator if and only if both $H(\boxK) \ne \varnothing$ and $L(\boxK) \ne \varnothing$.
\end{corollary}

\begin{proof}
Necessity follows from Theorem~\ref{thm:two-dir}. Conversely, take $h\in H(\boxK)$ and $p\in L(\boxK)$. Since $n+1$ is odd and both leading coefficients are positive, $h(-r),p(-r)<0$ for all sufficiently large $r$. Apply Theorem~\ref{thm:two-dir}(iii).
\end{proof}

\section{The monic image and its marginal intervals}\label{sec:projective}

This appendix explains geometrically why a variable-leading interval box cannot simply be replaced by an independent monic interval box: dividing by the leading coefficient maps the box onto a compact convex polytope strictly smaller than its coordinate marginal box, and the lost coupling is governed by the single leading ratio $\rho = u_n/\ell_n$.

Let $\boxK=B\times[\ell_n,u_n]$ be a Hurwitz box of order $n\ge1$, with $B=\prod_{j<n}[\ell_j,u_j]$. Normalize each coefficient vector by setting $x=a/a_n$.

\begin{proposition}[Exact monic image and independent envelope]\label{prop:projective}
The exact monic image $\mathcal{Q}(\boxK) \coloneqq \{a/a_n : a \in \boxK\}$ is the compact convex polytope
\begin{equation}\label{eq:monic-image}
  \mathcal{Q}(\boxK)
  = \bigl\{x \in \R^{n+1}_{>0} : x_n = 1,\ \ell_i x_j \le u_j x_i \ (0 \le i, j \le n)\bigr\}
  = \conv\bigl(B/u_n \cup B/\ell_n\bigr) \times \{1\}.
\end{equation}
For any fixed real polynomial $b \in \R[s]$, $b$ is a common SPR numerator for $\boxK$ if and only if it is a common SPR numerator for $\mathcal{Q}(\boxK)$ (equivalently, simultaneously for the two endpoint monic boxes $B/u_n$ and $B/\ell_n$). Furthermore:
\begin{enumerate}[label=(\roman*)]
  \item if $k = |S(\boxK)|$, then $\mathcal{Q}(\boxK)$ has affine dimension $\min(k, n)$;
  \item the smallest independent monic box containing $\mathcal{Q}(\boxK)$ is $\widehat{B} = \prod_{j=0}^{n-1}[\ell_j/u_n, u_j/\ell_n]$, and $\mathcal{Q}(\boxK) \subsetneq \widehat{B}\times\{1\}$ strictly whenever $n \ge 2$ and $\ell_n < u_n$.
\end{enumerate}
\end{proposition}

\begin{proof}
For $x>0$ with $x_n=1$, a common divisor $a_n$ exists exactly when $\max_i(\ell_i/x_i)\le\min_j(u_j/x_j)$, giving the linear inequalities in~\eqref{eq:monic-image}. Thus $\mathcal Q(\boxK)$ is convex and contains both endpoint boxes. Conversely, fixing the lower coefficients and varying $1/a_n$ from $1/u_n$ to $1/\ell_n$ traces a segment between the boxes. Positive scaling preserves the sign of the pairing, and linearity in the denominator reduces the test to the two boxes.

(i) Fixing the leading coefficient leaves one dimension per active lower coefficient. Varying it adds a direction if some lower coefficient is fixed, and otherwise the image already has dimension $n$. (ii) Coordinate extrema give $\widehat B$. If $\ell_n<u_n$ and $i,j<n$ are distinct, the simultaneous choices $x_i=\ell_i/u_n,\ x_j=u_j/\ell_n$ violate $\ell_i x_j\le u_jx_i$.
\end{proof}

\begin{example}[Unstable independent monic envelope]\label{ex:cubic-envelope}
Let $a(s)=1+3s+s^2+cs^3$ with $1\le c\le2$. Since $3>c$, the family is Hurwitz stable and has a common SPR numerator by Theorem~\ref{thm:V-le-8}. After normalization the constant and quadratic coefficients both equal $1/c$. Allowing them to vary independently admits $1+\tfrac32s+\tfrac12s^2+s^3$ in $\widehat B=[1/2,1]\times[3/2,3]\times[1/2,1]$. This polynomial is unstable since $\tfrac32\cdot\tfrac12<1$.
\end{example}

Proposition~\ref{prop:projective} shows that projecting a variable-leading box onto its monic coordinate marginals $L_i \coloneqq \ell_i/u_n$ and $U_i \coloneqq u_i/\ell_n$ ($0 \le i < n$) discards correlation information. The lost information is captured by a single scalar parameter $\rho \coloneqq u_n/\ell_n$. Dividing $\boxK$ by $\ell_n > 0$ yields the canonical form
\begin{equation}\label{eq:marginal-param}
  \boxK_\rho = \prod_{i=0}^{n-1}[\rho L_i, U_i] \times [1, \rho],
  \qquad 1 \le \rho \le R \coloneqq \min_{0 \le i < n} \frac{U_i}{L_i},
\end{equation}
whose exact monic image is $\mathcal{Q}_\rho = \{x \in \prod_{i<n}[L_i, U_i] : \rho L_i x_j \le U_j x_i\ (i, j < n)\} \times \{1\}$. Increasing $\rho$ strictly shrinks $\mathcal{Q}_\rho$ (for $n \ge 2$), preserving both Hurwitz stability and any common SPR numerator.

\begin{proposition}[Recovery from marginals and the critical ratio]\label{prop:marginals}
Fix $n\ge1$.
\begin{enumerate}[label=(\roman*)]
\item For given positive marginals, if at least one lower coordinate is known to be frozen, then $\rho=R$. This recovers the active set, exact image, stability and solvability.
\item There exist \emph{some} positive marginals and two full-width stable boxes $A,B$ sharing them, with no weak numerator for $A$ and a strict equal-degree solution for $B$, if and only if $\neg V_n$. Requiring in addition that the independent envelope of these marginals be stable gives the equivalent condition $\neg P_n$.
\item For each fixed set of marginals admitting such a pair there is a unique critical ratio $\rho_*\in(1,R)$. Among the stable boxes $\boxK_\rho$, there is no weak numerator below $\rho_*$, a weak numerator but no strict solution at $\rho_*$, and a strict equal-degree solution above it.
\end{enumerate}
\end{proposition}
\begin{proof}
(i) A frozen coordinate gives $\rho=U_i/L_i\ge R$, while $\rho\le R$.

(ii) The box $A$ disproves $V_n$. A stable independent envelope also disproves $P_n$ since it contains $\mathcal Q(A)$. Conversely, by the low-order constructions we need only consider $n\ge4$. Widen all intervals of a failing box slightly, keeping a leading coefficient fixed in the monic case. Lemma~\ref{lem:weak} and compactness give a stable box with no weak numerator. Holding the lower endpoints fixed, increase the upper endpoints linearly from the lower endpoints to the new upper endpoints. First loss occurs at $c\in(0,1)$ with a unit weak numerator. No slightly later box has a weak numerator. Otherwise each corner at $c$ has a lower coordinate strictly inside the later interval (since powers zero and two select opposite endpoints at every Kharitonov vertex, each corner's even part lies strictly inside the later box's even interval at every positive frequency). Both $X$ and $C$ are nonzero at a positive contact. This makes the pairing strict there, and a perturbation at the two ends would contradict first loss.

At $c$, multiply all lower-coordinate lower bounds and the leading upper bound by $r>1$ sufficiently close to one, keeping the marginals fixed. For a new corner taking the lower endpoint of the leading interval, compare directly. For the upper endpoint of the leading interval, first divide the \emph{entire corner} by $r$. In either case the resulting vector belongs to the original critical box, with a lower coordinate strictly inside its interval. The same weak numerator therefore pairs strictly at positive frequencies on the new box and a perturbation supplies a strict solution. Openness allows both constructions at the same slightly later parameter, giving $A,B$. In the monic case the unchanged later box is the stable independent envelope. Increase the ratio of $A$ slightly from one while fixing its marginals. Absence of weak solutions is open, so both boxes can be taken full-width.

(iii) Existence of a unit weak numerator is closed under limits of the parameter, and strict feasibility is open. Nesting of the images carries stability and either type of feasibility to larger ratios. Take the smallest weakly feasible ratio between the two given boxes. It is $\rho_*$. Increasing it slightly makes the solution strict by the preceding corner scaling, and inclusion then carries strict feasibility to $R$. This also proves uniqueness.
\end{proof}

\section*{Acknowledgements}
GPT-6 Astra assisted with calculations, proof development and manuscript preparation.

\section*{Formal proof}
The formal proof of the order classification is available at \href{https://github.com/dgjszy/RobustSPR/tree/v1.0.0}{\texttt{github.com/dgjszy/RobustSPR} (v1.0.0)}.

\bibliographystyle{plain}
\bibliography{references}

\end{document}